\documentclass[letterpaper,twocolumn,10pt]{usetex-v1}

\usepackage{times}
\usepackage{subfigure}
\usepackage{graphicx}
\usepackage{color}
\usepackage{endnotes}
\usepackage{listings}
\usepackage{wrapfig}
\usepackage{amsmath,amssymb}
\usepackage{makecell}
\usepackage{booktabs}
\usepackage{multirow}
\usepackage[hyphens]{url}
\usepackage{cite}
\usepackage{xfp}
\usepackage[colorlinks=true, linkcolor=green, citecolor=red, urlcolor=blue]{hyperref}
\usepackage{breakurl}
\usepackage{enumitem}
\usepackage[table]{xcolor}
\usepackage{xspace}
\usepackage{microtype}
\usepackage[font=small,labelfont=bf]{caption}
\usepackage{comment}
\usepackage{textcomp}
\usepackage{algorithm}
\usepackage[noend]{algpseudocode}

\usepackage{tikz}
\usepackage{amsmath}
\usepackage{multicol}
\usepackage{graphicx}
\usepackage{caption}
\usepackage{graphicx}
\usepackage{pifont}
\usepackage{algorithm}
\usepackage{subfigure}
\usepackage{enumitem}
\usepackage{multirow}
\usepackage{pifont}
\usepackage{booktabs}
\usepackage{xspace}
\usepackage{cleveref}
\usepackage{xcolor}
\usepackage{fancyhdr} 
\crefname{section}{§}{§§}
\Crefname{section}{§}{§§}

\usepackage[english]{babel}
\usepackage{blindtext}

\usepackage{pifont}

\usepackage[T1]{fontenc}
\usepackage[utf8]{inputenc}
\usepackage{pslatex}

\usepackage{mathptmx}
\DeclareMathAlphabet{\mathcal}{OMS}{cmsy}{m}{n}
\DeclareMathAlphabet{\mathrm}{OT1}{bch}{m}{n}
\DeclareMathAlphabet{\mathit}{OT1}{bch}{m}{it}

\setitemize{noitemsep,topsep=0em,parsep=0em,partopsep=3pt}

\renewcommand{\paragraph}[1]{\smallskip\noindent {\bf #1}}

\usepackage{colortbl}
\usepackage{enumitem}
\usepackage{multirow}
\usepackage{float}
\usepackage{tikz}
\usepackage{amsmath}
\usepackage{filecontents}
\usepackage[most]{tcolorbox}

\tcbset{
  findingbox/.style={
    enhanced,
    colback=gray!20,
    boxrule=0pt,
    left=0pt, right=0pt, top=0pt, bottom=0pt,
    before skip=8pt, after skip=8pt,
  }
}

\newcommand\ourname{{Yucca}\xspace}
\newcommand\ournamefs{{YuccaFS}\xspace}
\newcommand\baselineetob{E2B-diff-storage\xspace}
\newcommand\baselinefcfullcxl{FC-full-CXL\xspace}
\newcommand\baselinefcdiffcxl{FC-diff-CXL\xspace}

\newcommand{\mycirc}[2][black]{  \tikz[baseline=(char.base)]{
    \node[
      circle,
      fill=#1,
      draw=#1,
      inner sep=0.9pt,
      line width=0.5pt,
      text=white
    ] (char){\footnotesize #2};
  }}

\tcbset{
  findingbox/.style={
    enhanced,
    colback=gray!20,
    boxrule=0pt,
    left=0pt, right=0pt, top=0pt, bottom=0pt,
    before skip=8pt, after skip=8pt,
  }
}

\begin{document}

\date{}

\title{Life in the Fast Lane: Scaling Agent Sandboxes with Cross-Node Fan-Out}

\author{
Yanbo Zhou\textsuperscript{*}, Jinyoung Moon\textsuperscript{\dag}, Anisa Su\textsuperscript{\dag}, Kyumin Park\textsuperscript{\dag},\\
Dongjoo Seo\textsuperscript{\dag}, Zaifeng Pan\textsuperscript{*}, Yufei Ding\textsuperscript{*}, Steven Swanson\textsuperscript{*}\\[0.5ex]
\textit{\textsuperscript{*}UC San Diego \qquad \textsuperscript{\dag}Samsung Semiconductor}
}

\maketitle
\thispagestyle{plain}

\begin{abstract}
AI agents increasingly use tree-structured or parallel search to explore multiple trajectories. To support these search strategies, modern agent-cloud platforms provide sandbox \emph{fork} as a service, allowing agents to reuse execution states without replaying the entire action history. However, scaling beyond one node requires sharing captured sandbox states via distributed file systems (DFSs) and thus introduces substantial overhead when workloads outgrow a single node's capacity.
In this paper, we present \ourname, a memory management system for microVM sandboxes that enables direct sandbox fan-out across nodes over CXL fabrics. \ourname allows AI agents to efficiently branch their runtime states at any intermediate decision point and scale across the compute resources available throughout the entire rack.
Evaluated on a real CXL~2.0 memory pool, \ourname achieves remote forks in 40--90\,ms, outperforming E2B with DFS by 12.1--243.9$\times$ and the Firecracker baselines with CXL by 2.5--257.2$\times$. Across eight agent workloads, \ourname achieves geometric-mean speedups of 4.69$\times$ over E2B with DFS and 1.74--2.11$\times$ over Firecracker baselines with CXL.
\end{abstract}

\section{Introduction}
\label{sec:intro}
Agent clouds~\cite{deepseek-elastic-compute, kimi-k3, agent-cloud-e2b, agent-cloud-northflank, agent-cloud-flyio, agent-cloud-runloop, agent-cloud-vercel,agent-cloud-daytona} are emerging as a new infrastructure layer for AI agents. They provide isolated microVM sandbox environments~\cite{agent-cloud-e2b, agent-cloud-northflank, agent-cloud-flyio, agent-cloud-runloop, agent-cloud-vercel,agent-cloud-daytona-sandbox} where AI agents can execute tasks securely and offer elastic compute resources that keep long-running agents alive and scale rapidly to meet bursty demand. As AI agents increasingly employ tree-structured or parallel search strategies to explore multiple possible trajectories~\cite{yao2023tot,zhou2024lats,putta2024agentq,yu2024exact,tree-search-1}, they generate multiple intermediate execution states and require efficient state branching to reuse these states across independent paths~\cite{statefork,branch-out-1,branch-out-2,branch-out-3,branch-out-4}.

Our analysis of two agent-search traces, TraceML~\cite{traceml-dataset} and AgentRM~\cite{agentrm-dataset}, shows that more than 84.6\% of agent-search trees have at least four branches, and some can have up to 128 branches. Among these trees, more than 61.5\% have at least five intermediate states, with some having as many as 128 intermediate states. To support such agent-search strategies, modern agent-cloud platforms provide sandbox \emph{fork as a service}~\cite{fork-1-e2b,fork-2-daytona,agent-fork-workflow-1,agent-fork-workflow-2,agent-fork-workflow-3}, allowing agents to fan out and reuse intermediate execution states, including memory and running processes, without replaying the entire action history.

\begin{figure}[t]
	\centering
	\includegraphics[width=0.99\linewidth]{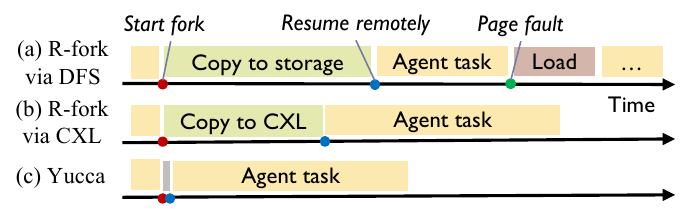}
	\caption{\textbf{Remote sandbox fan-out approaches.} (a) DFS-based remote forking incurs overheads from copying to storage and remote paging; (b) existing CXL-based approaches require copying memory into the CXL pool; (c) \ourname enables direct cross-node fan-out.}
	\label{fig:comparison-overview}
\end{figure}

Following this trend, various related efforts have been made to improve the efficiency of sandbox forking. They reduce checkpointing costs~\cite{agent-sandbox-1,agent-sandbox-2,agent-sandbox-3} or end-to-end fork costs~\cite{tclone,statefork} through incremental state capture and copy-on-write. However, these approaches are constrained by the scalability of a single node. Agent clouds must accommodate bursts of sandbox creation and rapidly scale to millions of concurrent sandboxes~\cite{deepseek-elastic-compute,kimi-k3,modal-sandbox-scaling,agent-cloud-daytona-sandbox-scaling}. Scaling beyond one node requires making captured sandbox states accessible to other nodes via distributed file systems (DFSs)~\cite{e2b-runtime-architecture,brooker2023ondemand,tencent-cloud-cross-node-fork}. 
As recently reported~\cite{agent-sandbox-fork-review}, cross-node forking can be much slower than local forking due to storage overhead (Figure~\ref{fig:comparison-overview}(a)), delaying agent exploration when workloads outgrow a single node's capacity.

Another body of work optimizes remote sandbox forking by leveraging RDMA through on-demand remote paging~\cite{rdma-fork}. While this avoids upfront memory state transfer via DFS, remote paging over RDMA can incur significant overhead during execution~\cite{cxlfork}. To further optimize remote fork, more recent work uses CXL to share memory snapshots across nodes~\cite{cxlfork,cxl-rdma-fork}. However, these systems primarily optimize restoration to reduce sandbox cold-start latency in serverless scenarios and treat snapshot creation or checkpointing as a one-time cost.
Unlike serverless workloads, an agent-search workflow can reach multiple intermediate states along its critical path and must repeatedly capture these states to fork new sandboxes. These snapshot/checkpoint costs therefore recur throughout the entire agent task, incurring substantial overhead (Figure~\ref{fig:comparison-overview}(b)).

In this paper, we propose using CXL fabrics to connect multiple nodes within a rack and enable (microVM-based) sandboxes to directly fan out onto any of these nodes. This would allow AI agents to efficiently branch their runtime states at any intermediate decision point and scale across the compute resources available throughout the entire rack.
However, realizing this goal raises four design challenges.

First, sandbox memory must be directly shareable across nodes without copying. Traditional hypervisors manage guest memory and snapshots separately. As a sandbox diverges from its base snapshot, its updates become host-local anonymous pages (i.e., private pages). Cross-node sharing under this model requires identifying these private pages and copying them into a separate snapshot image.
Second, cross-node consistency must be ensured with low overhead on existing CXL 2.0 memory pools, which lack cross-node cache coherence. Although existing work (e.g., CXLFork~\cite{cxlfork}) uses non-temporal stores to ensure consistency, repeatedly performing these operations on the critical path can incur substantial overhead.
Third, even if sandbox memory can be shared directly across nodes, the captured snapshot must remain immutable while allowing the parent sandbox to continue evolving. Direct sharing avoids memory-copy overhead, but subsequent parent writes may corrupt the captured state; copying the pages would decouple the snapshot from parent writes but reintroduce this overhead.
Lastly, multiple sandboxes must be restored concurrently from shared snapshot pages without compromising isolation. Modifications by one sandbox must not affect the snapshot or become visible to others. Copying the snapshot for each sandbox would guarantee isolation but increase restoration latency and memory consumption.

To address these challenges, we present \ourname, a memory management system for microVM sandboxes that enables direct cross-node fan-out over CXL fabrics (Figure~\ref{fig:comparison-overview}(c)). \ourname uses a distributed in-memory filesystem, \ournamefs, as the abstraction for sandbox memory management. \ournamefs maintains a centralized index that maps each sandbox's guest-physical memory to the CXL memory pool, including both shared and private pages, making sandbox memory directly shareable across nodes via reference-based cloning.

Building on this abstraction, \ourname introduces three key mechanisms.
First, a software-based consistency mechanism coordinates cross-node file sharing on CXL 2.0 hardware through an export--acquire protocol and achieves low overhead through selective cache writeback and parallel cache maintenance.
Next, a snapshot mechanism enables fast snapshotting by transferring ownership of the sandbox's private memory pages to an immutable snapshot without copying guest memory, while allowing the parent sandbox to continue evolving via copy-on-write.
Lastly, a restoration mechanism fans out a snapshot into separate guest-memory files through file cloning, enabling concurrent restoration of multiple sandboxes with shared memory while preserving isolation through copy-on-write.

\ourname is implemented on Linux 6.17.0 with an \ournamefs kernel module, a KVM extension, and a userspace coordinator. We integrate \ourname with Firecracker~\cite{agache2020firecracker}, a hypervisor for microVM-based sandboxes, by implementing a new guest-memory backend. The coordinator provides E2B-compatible interfaces~\cite{e2b-sandbox-api} for sandbox lifecycle management across nodes connected to a CXL shared memory pool.

We evaluate \ourname on a real CXL 2.0 memory pool. The testbed consists of two Intel Xeon servers, each with four PM1753 SSDs~\cite{samsung-pm1753} and four NVIDIA RTX PRO 6000 GPUs~\cite{nvidia-rtx-pro-6000-blackwell}, connected to an H3P CXL 2.0 memory pool~\cite{h3-cxl-memory-pool}. We compare \ourname against the self-hosted E2B runtime~\cite{e2b-runtime}, which uses an NFS shared file system to transfer snapshots for remote forks, and Firecracker's full~\cite{firecracker-snapshot-full} and differential snapshots~\cite{firecracker-snapshot-diff} extended with CXL for remote forks, using microbenchmarks and real agent workloads.

Across 1--16\,GB sandboxes, 0--80\% dirty memory, and up to 16 concurrent children, \ourname completes remote forks in 40--90\,ms, achieving speedups of 12.1--243.9$\times$ over E2B and 2.5--257.2$\times$ over the Firecracker baselines with CXL. Across eight real agent workloads, \ourname achieves the lowest execution latency, with geometric-mean speedups of 4.69$\times$ over E2B and 1.74--2.11$\times$ over the Firecracker baselines.

The rest of this paper is organized as follows. We first provide background and motivation (\S\ref{sec:background}), identify design challenges and outline \ourname's approach (\S\ref{sec:design_overview}), and describe its design (\S\ref{sec:design}) and implementation (\S\ref{sec:implementation}). We then evaluate \ourname (\S\ref{sec:evaluation}), discuss related work (\S\ref{sec:related}), and conclude the paper (\S\ref{sec:conclusion}).

\section{Background and Motivation}
\label{sec:background}
\ourname targets microVM-based sandboxes in agent cloud infrastructure.
This section provides relevant background and discusses
the limitations of existing approaches.

\subsection{Agent Cloud and Sandboxes}
\label{sec:background:agent-cloud-sandbox}
Agent cloud is the infrastructure layer that AI agents run on. It provides isolated environments where agents can execute tasks securely, and offers elastic compute resources that keep long-running agents alive and can scale immediately to meet the urgent demands. From usage perspectives, agent cloud spans from private cloud for agentic training and evaluation~\cite{deepseek-elastic-compute, kimi-k3} to public cloud for public users~\cite{agent-cloud-e2b, agent-cloud-northflank, agent-cloud-flyio, agent-cloud-runloop, agent-cloud-vercel,agent-cloud-daytona}.

Containers (e.g., Docker container~\cite{docker-containers}) and microVMs (e.g., Firecracker~\cite{agache2020firecracker}) are two common backends for agent sandboxes. MicroVMs leverage hardware virtualization and separate guest kernels, and thus provide stronger isolation boundaries than containers for executing agent-generated code and conducting complex tasks in multi-tenant environments~\cite{docker-sandboxes-microvms, deepseek-elastic-compute}. MicroVMs are therefore adopted by many agent-cloud platforms as the sandbox to provide secure environments for AI agents~\cite{agent-cloud-e2b, agent-cloud-northflank, agent-cloud-flyio, agent-cloud-runloop, agent-cloud-vercel,agent-cloud-daytona-sandbox}.

\begin{figure}[t]
    \centering
    \includegraphics[width=0.465\linewidth]{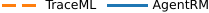}\par\vspace{2pt}
    \begin{minipage}{0.49\linewidth}
        \centering
        \includegraphics[width=\linewidth]{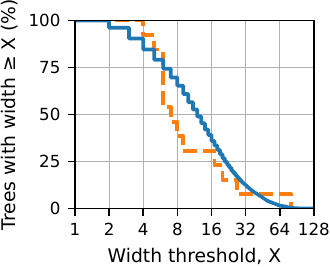}
        \caption*{(a) Tree width}
    \end{minipage}\hfill
    \begin{minipage}{0.49\linewidth}
        \centering
        \includegraphics[width=\linewidth]{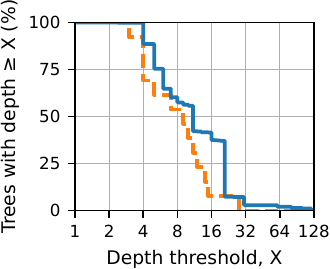}
        \caption*{(b) Tree depth}
    \end{minipage}
    \caption{\textbf{Characteristics of agent search trees.} Complementary CDFs over all complete search trees from two open-source traces: TraceML~\cite{traceml-dataset} and AgentRM~\cite{agentrm-dataset}. Width is the number of root-to-leaf alternatives; depth is the root-to-leaf path length.}
    \label{fig:agent-search-tree-shape}
\end{figure}

\subsection{Agents Demand Efficient Sandbox Branching}
Modern AI agents increasingly rely on tree-structured or parallel search strategies to solve complex tasks. These strategies demand efficient state branching supported by sandboxes to reuse intermediate execution states across independent paths.

\paragraph{Agent search strategies.} LLM-based AI agents solve complex tasks by iteratively reasoning, taking actions, and observing feedback~\cite{yao2023react}.
Rather than following a single trajectory, modern agents employ tree-structured or parallel search to explore multiple possible trajectories and improve task success rates~\cite{yao2023tot,zhou2024lats,putta2024agentq,yu2024exact,tree-search-1}.
In such strategies, the LLM generates multiple branches from intermediate states, allowing the agent to explore different candidate actions in parallel~\cite{parallel-search-1,parallel-search-2,branch-out-4}.
In stateful workflows, each branch must inherit the state established by the shared execution history and allow that state to evolve independently~\cite{statefork,branch-out-1,branch-out-2,branch-out-3,branch-out-4}.

We use two open-source traces, TraceML~\cite{traceml-dataset} and AgentRM~\cite{agentrm-dataset}, to characterize real agent search strategies by width (i.e., the number of root-to-leaf alternatives) and depth (i.e., the length of a root-to-leaf path). TraceML contains 13 complete search trees from long-running machine-learning tasks. Among these trees, 92.3\% have a width of at least four, and 38.5\% have a width of at least eight (Figure~\ref{fig:agent-search-tree-shape}(a)). For depth, 61.5\% reach at least five, and 38.5\% reach at least ten (Figure~\ref{fig:agent-search-tree-shape}(b)).
AgentRM shows a similar pattern across 10,849 complete search trees from household tasks, scientific experiments, and product searching. Among these trees, 84.6\% have a width of at least four, and 65.4\% have a width of at least eight (Figure~\ref{fig:agent-search-tree-shape}(a)). For depth, 75.5\% reach at least five, and 55.8\% reach at least ten (Figure~\ref{fig:agent-search-tree-shape}(b)). In summary, real agent search trees are both wide and deep.

\paragraph{Fork as a service.} To support such agent search strategies, agent-cloud platforms provide a sandbox \emph{fork} primitive that allows agents to reuse intermediate execution states without replaying the entire action history~\cite{fork-1-e2b,fork-2-daytona,agent-fork-workflow-1,agent-fork-workflow-2,agent-fork-workflow-3}, thus reducing redundant computation and enabling concurrent exploration.
Fork clones a running sandbox into several branches. Each branch starts from the same machine state, including memory and running processes, and then diverges independently.
In agent workflows, an agent can reach a decision point, fork the running sandbox into several branches, run a different path in each, and keep the branch that produces the best result~\cite{agent-fork-workflow-1,agent-fork-workflow-2,agent-fork-workflow-3,branch-out-1}.

\begin{figure}[t]
    \centering
    \includegraphics[width=0.40\linewidth]{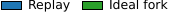}\par\vspace{2pt}
    \begin{minipage}{0.49\linewidth}
        \centering
        \includegraphics[width=\linewidth]{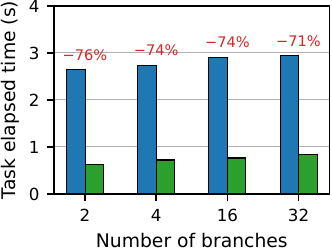}
        \caption*{(a) Task elapsed time}
    \end{minipage}\hfill
    \begin{minipage}{0.49\linewidth}
        \centering
        \includegraphics[width=\linewidth]{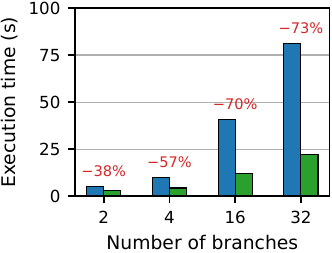}
        \caption*{(b) Cumulative execution time}
    \end{minipage}
    \caption{\textbf{Benefits of sandbox forking.} Ideal fork reuses intermediate state at zero cost. Percentages show reductions relative to replay from the root in (a) wall-clock time until all branches finish and (b) cumulative execution time across all branches.}
    \label{fig:agent-search-replay-cost}
\end{figure}

We quantify the benefit of forking using a controlled SWE-bench Verified workload~\cite{jimenez2024swebench} by comparing replay from the root with an ideal fork that reuses the intermediate state at zero cost. At fan-outs of 2--32, the ideal fork reduces end-to-end task time by 71--76\% (Figure~\ref{fig:agent-search-replay-cost}(a)) and cumulative execution time (i.e., total computation across all branches) by 38--73\% (Figure~\ref{fig:agent-search-replay-cost}(b)). These results show that reusing intermediate state can substantially reduce both task latency and redundant computation.

\subsection{Limitations of Existing Forking Approaches}
\label{sec:background:existing-approaches-insufficient}
Various sandbox forking approaches or related optimizations have been proposed, but they are either constrained by scalability on a single node or incur substantial overhead. 

\paragraph{Limited scalability on a single node.}
Existing snapshot and restore mechanisms enable sandbox forking by capturing sandbox state as a snapshot and restoring multiple sandboxes from the same snapshot~\cite{firecracker-snapshotting}.
More recent work improves the efficiency of checkpointing or the entire forking process for agentic scenarios~\cite{agent-sandbox-1,agent-sandbox-2,agent-sandbox-3,statefork,tclone} through incremental state capture and copy-on-write.
However, these approaches focus on a single node, limiting concurrent agent execution to that node's available CPU and memory resources.

Agent clouds must accommodate bursts of sandbox creation and rapidly scale to millions of concurrent sandboxes~\cite{deepseek-elastic-compute,kimi-k3,modal-sandbox-scaling,agent-cloud-daytona-sandbox-scaling}.
Scaling beyond one node requires making the captured snapshot accessible to other nodes via distributed file systems~\cite{e2b-runtime-architecture,brooker2023ondemand,tencent-cloud-cross-node-fork}, which incurs additional storage overhead.
These cross-node costs delay agent exploration when workloads exceed a single node's capacity~\cite{agent-sandbox-fork-review}.

\paragraph{High costs of remote paging and memory copying.}
Recent work leverages RDMA and CXL to scale sandboxes beyond a single node via remote forking. These designs primarily optimize restoration to reduce sandbox cold-start latency in serverless scenarios, but incur execution and snapshot creation overheads due to remote paging and memory copying.

Mitosis~\cite{rdma-fork} enables fast remote sandbox forking through on-demand paging over RDMA during sandbox restoration and execution on remote nodes. This approach however incurs high latency during page faults~\cite{cxlfork}. For agentic workloads, these page-fault delays can accumulate across successive branching steps, increasing overall exploration latency.

CXLFork~\cite{cxlfork} optimizes remote sandbox forking for low memory access latency by sharing snapshots in a CXL memory pool. Aquifer~\cite{cxl-rdma-fork} further explores hierarchical RDMA and CXL memory pools for microVM snapshots by avoiding copies of zero pages and placing cold and hot pages in the respective pools.
However, both approaches treat memory snapshotting as a one-time cost and require memory copying during snapshot creation: CXLFork copies the container's entire memory state into the CXL pool, while Aquifer copies non-zero snapshot pages into the respective pools.
For agentic workloads, each new branch point requires capturing the current execution state before launching child sandboxes. Snapshot creation or checkpointing costs therefore recur throughout agent exploration and can be substantial.

\section{Designing Cross-Node Fan-Out via CXL}
\label{sec:design_overview}
We propose using a CXL fabric to interconnect nodes within a rack and enable sandboxes to directly fan out across nodes. This allows AI agents to branch from intermediate execution states and scale across rack-wide compute resources. This section first describes the key challenges in realizing cross-node fan-out and then presents an overview of \ourname's approach.

\subsection{Challenges}
\label{sec:design_overview:challenges}
As agent workloads repeatedly branch along their critical paths, enabling fast cross-node sandbox fan-out for such workloads raises the following design challenges.

\paragraph{C1: How to make sandbox memory directly shareable across nodes without copying guest memory?}
CXL enables multiple nodes to share memory, providing a natural foundation for cross-node sandbox fan-out.
However, traditional hypervisors manage guest memory and snapshots separately. As a sandbox diverges from the base snapshot, its updates become host-local anonymous pages (i.e., private pages).
Sharing sandbox memory across nodes requires identifying these private pages via KVM dirty tracking on the originating node and copying their contents via host-side memory mappings into a separate snapshot image. Therefore, direct sharing requires a centralized memory management system that tracks each sandbox's private pages across nodes.

\paragraph{C2: How to ensure cross-node consistency with low overhead on currently available CXL 2.0 hardware?}
Current CXL 2.0 memory pools do not provide cache coherence across nodes. Although existing work (e.g., CXLFork~\cite{cxlfork}) uses non-temporal stores to maintain consistency on CXL 2.0 hardware, repeatedly performing such operations on the critical path can introduce substantial overhead. To make cross-node fan-out practical on CXL 2.0 hardware, the system should guarantee cross-node consistency with low overhead.

\paragraph{C3: How to preserve snapshot immutability while allowing the parent sandbox to continue evolving?} Even if sandbox memory can be shared directly across nodes, a snapshot must preserve a point-in-time state while the parent sandbox resumes execution. As the snapshot and parent sandbox initially reference the same memory, subsequent writes by the parent may modify the captured state. Copying the parent's pages into a separate snapshot would provide isolation and decouple the snapshot from the parent, but would reintroduce memory-copy overhead.
Therefore, the system should preserve snapshot immutability and isolate parent writes without copying guest memory during snapshot creation.

\paragraph{C4: How to concurrently restore multiple sandboxes from shared snapshot pages while preserving isolation?} Efficient restoration requires multiple sandboxes to share the same snapshot. However, such sharing must not compromise isolation: modifications by one sandbox must not affect the snapshot or become visible to other sandboxes. Copying the snapshot for every child would guarantee isolation but cause restoration time and memory consumption to grow. Thus, the system should share snapshot pages while preserving isolation without copying the snapshot into separate images.

\subsection{\ourname Overview}
\label{sec:design_overview:overview}
To address these challenges, we present \ourname, a memory-management system that achieves direct sandbox fan-out across distributed nodes via CXL with the following designs.

\begin{figure}[t]
	\centering
	\includegraphics[width=0.99\linewidth]{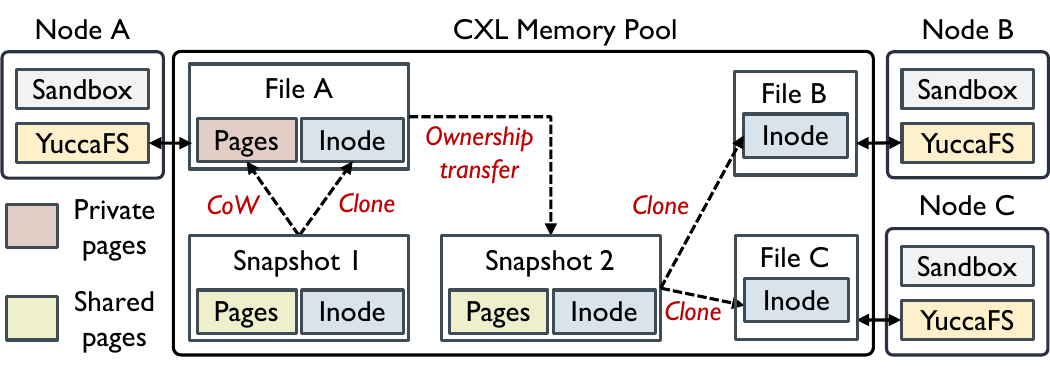}
	\caption{\textbf{Overview of \ourname system architecture.} \ourname leverages a distributed in-memory filesystem, \ournamefs, as the abstraction for sandbox memory management. Snapshots can be instantly created via file ownership transfer and restored via file cloning by other nodes connected via CXL fabrics without copying guest memory.}
	\label{fig:arch}
\end{figure}

\paragraph{Abstraction.} \ourname uses a distributed in-memory filesystem, \ournamefs, as the abstraction for sandbox memory management (\S\ref{sec:design:radix}).
As shown in Figure~\ref{fig:arch}, each sandbox's guest memory is backed by a file in the CXL memory pool;
the sandbox hypervisor interacts with \ournamefs to manage physical memory and create memory snapshots.
Inside \ournamefs, it uses a range-based radix tree as the index to organize mappings from each sandbox's guest-physical memory to the CXL memory pool, including their shared pages and private pages. 
With this centralized index, \ournamefs makes sandbox memory directly shareable across nodes by referencing the same pages in the CXL memory pool (i.e., addressing C1).

\paragraph{Mechanisms.} Based on the \ournamefs abstraction, \ourname achieves direct cross-node sandbox fan-out with three key mechanisms. 
First, a software-based consistency mechanism coordinates cross-node file sharing on CXL 2.0 hardware through an export-acquire protocol (\S\ref{sec:design:consistency}).
The protocol leverages the radix index to restrict CPU cache writeback to private data ranges and parallelizes cache maintenance across CPU cores, enabling cross-node consistency with low overhead (i.e., addressing C2).

Next, a snapshot mechanism enables fast snapshotting by transferring ownership of the sandbox's private pages to an immutable snapshot (\S\ref{sec:design:snapshot-create}).
The parent sandbox retains access to the same pages and uses copy-on-write for subsequent updates.
This design allows the sandbox to continue evolving while preserving an immutable snapshot, without copying guest memory during snapshot creation (i.e., addressing C3).

Lastly, a restoration mechanism fans out a snapshot into separate guest memory files via file cloning to allow multiple sandboxes to restore concurrently (\S\ref{sec:design:snapshot-restore}).
Child sandboxes initially share the snapshot's pages and can evolve independently with isolation via copy-on-write (i.e., addressing C4).

\paragraph{Usage.}
\ourname can be integrated with existing sandbox hypervisors by adding a new guest-memory backend and extending KVM. \ourname also provides a coordinator for sandbox lifecycle management across nodes connected to a CXL shared memory pool. We describe the implementation details in \S\ref{sec:implementation}.
\section{\ourname Design}
\label{sec:design}
This section details the design of \ourname.
We first introduce the \ournamefs abstraction and its consistency mechanism, then describe how \ourname builds on this abstraction to realize fast cross-node sandbox fan-out via snapshot and restoration.

\subsection{Abstraction for Cross-Node Memory Sharing}
\label{sec:design:radix}
\ournamefs leverages a range-based radix tree to index file data pages in the CXL memory pool.
Building on this index, \ournamefs enables direct memory sharing via reference-based cloning. To reduce CXL access latency, \ournamefs caches frequently accessed pages in each node's local DRAM.

\begin{figure}[t]
	\centering
	\includegraphics[width=0.99\linewidth]{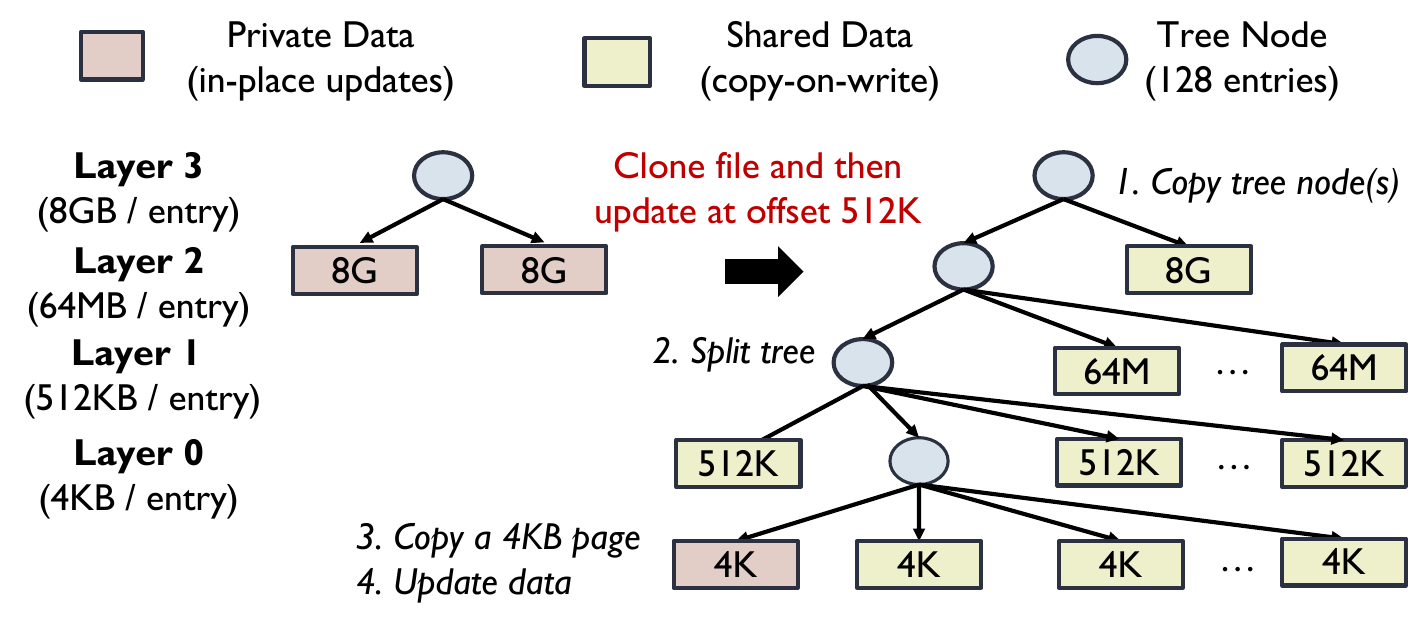}
	\caption{\textbf{Overview of \ournamefs file index.} The index uses four layers to represent contiguous data ranges at different granularities. To clone a file, \ournamefs copies only tree nodes and shares data pages with the source file. Subsequent writes on shared data use copy-on-write to preserve isolation between files.}
	\label{fig:raix-map}
\end{figure}

\paragraph{Range-based radix tree as the index.}
\ournamefs leverages a four-level radix tree to index file pages and compactly represent contiguous data ranges (Figure~\ref{fig:raix-map}).
Each tree node contains multiple entries.
An entry either directly identifies a contiguous data range (data entry) or points to a tree node at the next lower level (node entry), which represents that range as smaller contiguous ranges or individual pages.
Data entries at levels 3, 2, 1, and 0 cover 8\,GB, 64\,MB, 512\,KB, and 4\,KB, respectively.
Each data entry records whether its pages are private to this file or shared with other files.

\paragraph{Memory sharing via reference-based cloning.}
Building on the radix-tree index, \ournamefs enables memory sharing by allowing multiple files to reference the same physical data pages. It exposes this capability via file cloning, which copies only the index tree into a new inode while retaining references to the underlying data pages and marking the corresponding entries as shared.
Subsequent writes to shared pages trigger copy-on-write to preserve isolation between memory files. When a write affects only part of a large contiguous data range, \ournamefs splits the radix tree as needed to support fine-grained updates while keeping the remaining pages shared.

Figure~\ref{fig:raix-map} shows an example of how \ournamefs shares the data pages of a 16\,GB file and updates shared data. The source file consists of two 8\,GB contiguous data ranges, represented by two data entries in a tree node at layer 3.
To share these data pages with other nodes, \ournamefs on each target node clones the file by copying only this tree node and marking its two data entries as shared.
If a target node updates shared data (e.g., at offset 512\,KB), \ournamefs replaces the corresponding data entry with a node entry and expands the affected path down to layer 0 (see the right tree in Figure~\ref{fig:raix-map}), where each data entry identifies a single 4\,KB page. It then copies the target page from the source file, updates it, and marks the copy as private, allowing subsequent writes in place.

\paragraph{Bridging the latency gap via caching.}
To make memory directly shareable across nodes, \ournamefs keeps all file pages in the CXL memory pool. However, accessing CXL memory incurs higher latency than accessing local DRAM. To reduce this gap without compromising cross-node sharing, \ournamefs caches shared pages in local DRAM when their access frequency exceeds a hotness threshold (e.g., accessed more than once).
Cached pages can be served locally, while writes invalidate cached copies before updating data in CXL memory. As CXL memory always holds the up-to-date copy, file cloning does not need to flush, copy, or transfer the DRAM cache. This design trades cache warm-up and write-invalidation overhead for local-DRAM read performance without adding cache synchronization to the critical path.

\subsection{Cross-Node Consistency via Export-Acquire}
\label{sec:design:consistency}
\ournamefs ensures cross-node consistency with low overhead through three techniques.
First, it isolates mutable filesystem state in per-node regions to avoid frequent cross-node coordination.
Second, it uses an export-acquire consistency protocol to coordinate cross-node file sharing.
Third, it parallelizes cache maintenance to reduce the protocol's handoff latency.

\paragraph{Isolating mutable state.}
To reduce cross-node coordination without hardware cache coherence, \ournamefs organizes its filesystem space into per-node allocation regions.
Each node allocates file indexes and private data pages from its assigned region and maintains independent allocator state.
This organization allows allocations and updates of file indexes and private data pages to use node-local synchronization, avoiding cross-node coordination and cache maintenance.

\begin{figure}[t]
	\centering
	\includegraphics[width=0.98\linewidth]{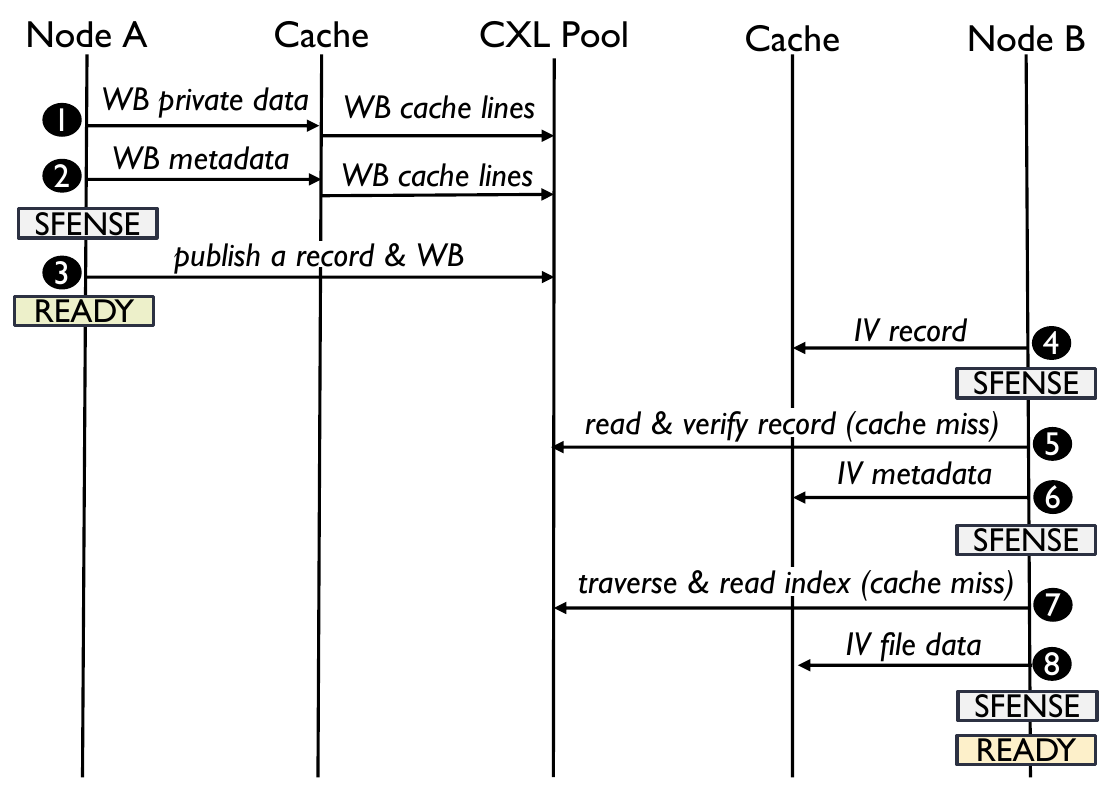}
	\caption{\textbf{Workflow of the consistency protocol.}
	The source node A writes back cache lines covering private data and file metadata, and publishes a record for verification before marking the file as ready for sharing.
	The destination node B verifies the record and invalidates cache lines covering metadata and data before marking the file as ready for use. \textbf{WB}: write back; \textbf{IV}: invalidate.}
	\label{fig:consisteny-workflow}
\end{figure}

\paragraph{Consistency protocol.}
\ournamefs utilizes an export-acquire consistency protocol for cross-node file sharing. Figure~\ref{fig:consisteny-workflow} shows the overall workflow.
To export a file to other nodes, \ournamefs first traverses the file's radix index and uses \texttt{CLWB} to write back cache lines covering data ranges marked as \emph{private} (\mycirc{1}).
It then writes back the file's metadata, including the radix index, inode, and directory entries (\mycirc{2}).
Finally, \ournamefs uses \texttt{SFENCE} to ensure that data and metadata writeback completes and then publishes a record to indicate that the file is ready for sharing (\mycirc{3}). To use the file on other nodes, a coordinator sends the checksum of the file record to the target node and notifies it to acquire (details in \S\ref{sec:implementation}).

To acquire an exported file, \ournamefs on the target node first uses \texttt{CLFLUSHOPT} to invalidate cache lines covering the file record (\mycirc{4}), then reads the file record and verifies its correctness with the received checksum (\mycirc{5}).
Next, it invalidates cache lines covering metadata, including directory entries, the inode, and the radix index (\mycirc{6}).
After that, it traverses the radix index (\mycirc[]{7}) and invalidates cache lines covering the referenced data ranges (\mycirc[]{8}).
For each step, \ournamefs uses \texttt{SFENCE} to ensure that the operations complete before proceeding to the next step.
After all steps are complete, \ournamefs marks the file as ready for use, allowing the new node to clone it and share its referenced pages.

\paragraph{Parallelizing cache writeback and invalidation.}
To reduce export and acquire latency, \ournamefs parallelizes cache writeback and invalidation across multiple CPUs.
During radix traversal, \ournamefs collects data ranges, splits large ranges into smaller pieces, and distributes the work across available CPUs.
Each CPU writes back or invalidates its assigned ranges and executes \texttt{SFENCE} to ensure that its cache operations complete.
\ournamefs waits for all tasks to finish before publishing an exported file or marking an acquired file ready.

\subsection{Fast Snapshotting via File Ownership Transfer}
\label{sec:design:snapshot-create}
\ourname generates immutable memory snapshots via file ownership transfer without copying any guest memory data. It first preserves the guest memory state, then transfers ownership of private data pages from the guest memory file to an immutable snapshot file, and finally invalidates guest memory mappings before resuming the sandbox.

\begin{figure}[t]
	\centering
	\includegraphics[width=0.97\linewidth]{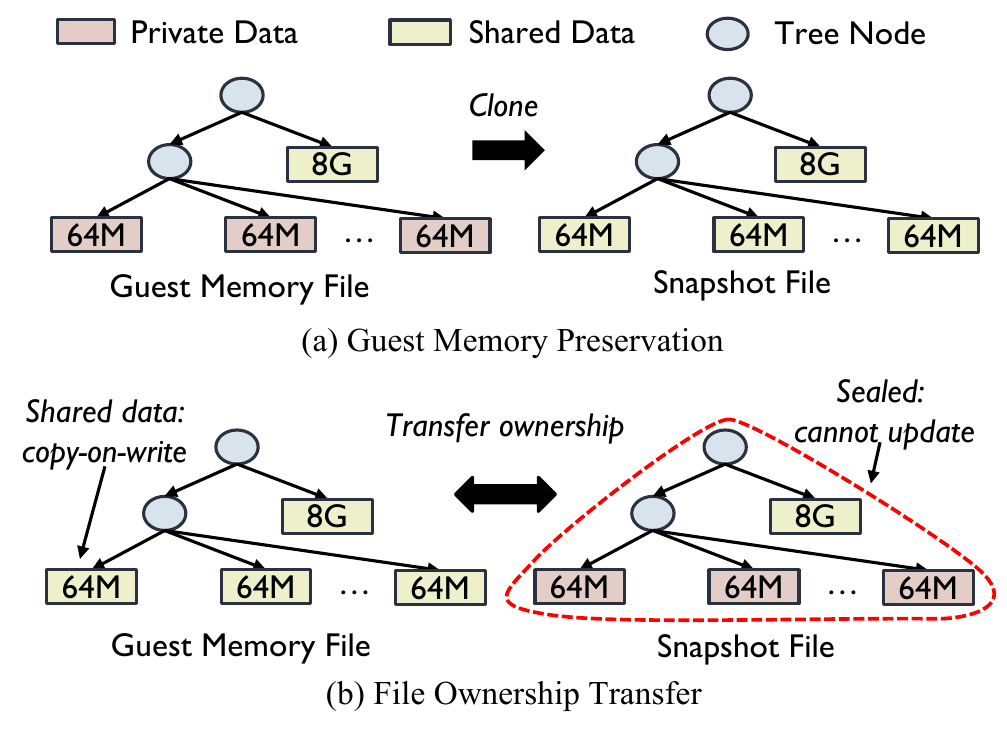}
	\caption{\textbf{Process of memory snapshot.} \ourname generates a snapshot by cloning the guest memory file to a snapshot file (a) and transferring ownership of private data to the snapshot (b). After that, the snapshot file is sealed and cannot be updated, and the original guest memory file uses copy-on-write to update the referenced data.}
	\label{fig:snapshot-create}
\end{figure}

\paragraph{Preserving memory state.}
\ourname first preserves the sandbox's guest memory state so that the snapshot corresponds to a consistent execution point.
To achieve this, \ourname pauses the sandbox and captures its vCPU and device state.
For guest memory, \ourname clones the guest memory backing file into a new snapshot file that references the same data pages without copying any guest memory data (Figure~\ref{fig:snapshot-create}(a)).

\paragraph{Transferring file ownership.}
After preserving memory state, \ourname transfers ownership of the sandbox's private data pages to the snapshot file and seals the snapshot file.
To support this operation, \ournamefs provides an \emph{ownership transfer} operation that transfers ownership of a file's private data to a destination file and seals the destination file by marking it as immutable in its inode (Figure~\ref{fig:snapshot-create}(b)).

The transferred pages remain in their original locations: their index entries are marked private in the destination file (i.e., snapshot file) and shared in the source file (i.e., guest memory backing file), with both referencing the same data.
By transferring ownership, \ourname prevents in-place updates to previously private data in the guest memory file, which would otherwise corrupt the snapshot, and allows the parent sandbox to continue evolving (e.g., by updating its guest memory) via copy-on-write.

\paragraph{Invalidating guest memory mappings.}
After transferring file ownership, \ourname notifies KVM to invalidate the previously established mapping (see details in \S\ref{sec:design:snapshot-restore}) between Guest Physical Address (GPA) and Host Physical Address (HPA) in Extended Page Table (EPT).
\ourname then resumes the sandbox on the same guest memory backing file, which initially shares all pages with the snapshot.
By invalidating the GPA-to-HPA mappings, \ourname makes subsequent writes to shared pages reach \ournamefs via KVM page faults, and \ournamefs then allocates new private pages via copy-on-write.
The sandbox can therefore continue evolving without corrupting the snapshot.

\subsection{Concurrent Restoration via Snapshot Fan-out}
\label{sec:design:snapshot-restore}
\ourname restores multiple sandboxes concurrently while preserving isolation via snapshot fan-out without copying guest memory.
It clones the snapshot into separate guest memory files to restore sandboxes.
At runtime, KVM interacts with \ournamefs to establish guest memory mappings on demand.
To reduce allocation contention during concurrent restoration, \ournamefs reserves pages in batches for each CPU.

\begin{figure}[t]
	\centering
	\includegraphics[width=0.99\linewidth]{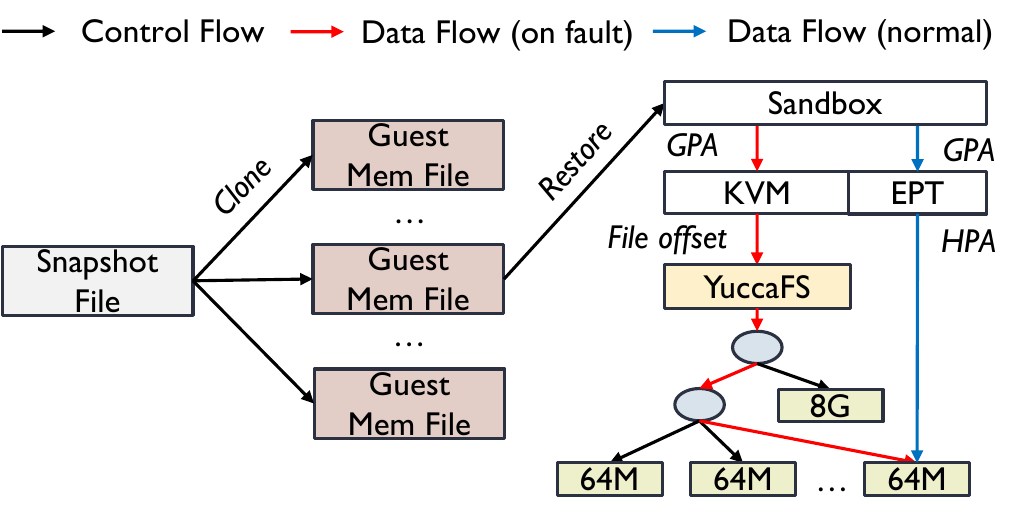}
	\caption{\textbf{Sandbox restoration and memory access.}
	\ourname clones the snapshot file to several guest memory files and restores sandboxes from these files directly. Guest memory accesses are handled by KVM on page faults to establish GPA-to-HPA mappings.}
	\label{fig:restore}
\end{figure}

\paragraph{Snapshot fan-out via file cloning.}
At first, \ourname rapidly fans out a memory snapshot into separate guest memory backing files via file cloning (Figure~\ref{fig:restore}).
Each guest memory backing file copies only the radix index and shares the snapshot's data pages.
The hypervisor then maps each cloned file into its host address space and registers the mapped region as guest physical memory with KVM to restore sandboxes.

\paragraph{Establishing guest memory mappings.}
At runtime, when the guest first reads a shared page whose GPA-to-HPA mapping has not yet been established in EPT, the access triggers a KVM page fault, and the page-fault handler invokes \ournamefs to resolve the corresponding file offset to a page in the CXL memory pool (see data flow on fault in Figure~\ref{fig:restore}). KVM then establishes a GPA-to-HPA mapping in EPT and marks it as \emph{read-only}, allowing subsequent reads to access the shared page directly (see normal data flow in Figure~\ref{fig:restore}).

Guest writes to shared pages are handled by \ournamefs through copy-on-write, giving each sandbox a private copy before writable access is granted.
When the guest writes to a shared page, the access triggers a KVM page fault, and the write-fault handler invokes \ournamefs to allocate a private 4\,KB copy in the CXL memory pool and update the file's index.
KVM then establishes a \emph{writable} GPA-to-HPA mapping to the new page in EPT.
Because private pages remain in the CXL pool and are indexed by their backing files, the sandboxes can evolve independently and later create new snapshots without copying guest memory using the same mechanism in \S\ref{sec:design:snapshot-create}.

\paragraph{Optimizing concurrent restoration with page reservation.}
When multiple sandboxes on the same node are restored concurrently, their copy-on-write operations contend for the page allocator in the filesystem.
To reduce this contention, \ournamefs reserves pages in batches for each CPU.
Each CPU core serves copy-on-write allocations from its local reserve and replenishes it from the shared pool when exhausted.
This reduces page allocation contention and keeps restoration latency relatively stable as the number of concurrently restored sandboxes increases.

\section{Implementation}
\label{sec:implementation}
\begin{figure}[t]
	\centering
	\includegraphics[width=0.99\linewidth]{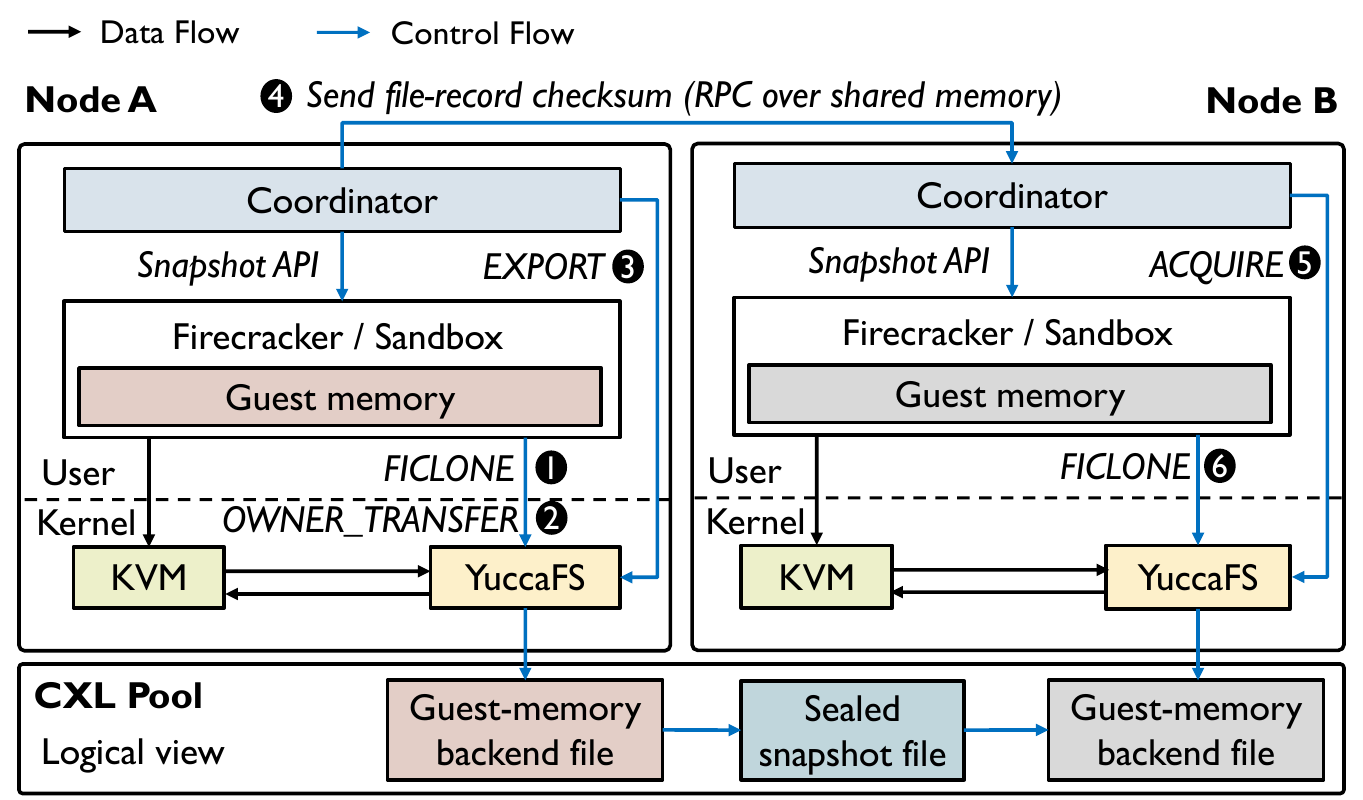}
	\caption{\textbf{Overview of \ourname implementation.} \ourname consists of \ournamefs, an extended KVM module, and a userspace coordinator. The coordinator provides E2B-compatible interfaces and interacts with \ournamefs to coordinate snapshot sharing across nodes.}
 	\label{fig:implementation}
\end{figure}

\ourname is implemented on Linux 6.17.0 and consists of a kernel filesystem module (\ournamefs), an extended KVM, and a userspace coordinator\footnote{We used Codex~\cite{openai-codex} to assist with code implementation, debugging, and testing. All architectural decisions and system design were conducted by the authors. AI-generated code was reviewed and validated by the authors.}.
This section describes the implementation details of these components and their integration with existing sandboxes. Figure~\ref{fig:implementation} shows an overview.

\paragraph{Filesystem.}
\ournamefs operates directly on \texttt{DAX} devices and provides several configuration and control interfaces (Table~\ref{tab:implementation:interfaces}).
For nodes sharing a CXL memory pool, \texttt{mkfs} runs once on one node to initialize the filesystem and partition allocation regions according to the number of nodes.
The other nodes can then mount \ournamefs by specifying their node IDs, which automatically select assigned allocation regions in the device.

The control interfaces are exposed via \texttt{ioctl} primitives.
\ournamefs supports file cloning through the standard \texttt{FICLONE} primitive. It adds a \texttt{OWNER\_TRANSFER} primitive to transfer ownership of a file's private pages to a destination file and seal the destination file.
To ensure consistency on CXL 2.0 hardware, \ournamefs provides two additional primitives, \texttt{EXPORT} and \texttt{ACQUIRE}, to export and acquire files, respectively.

\paragraph{Integration with sandboxes.}
We integrate \ourname with Firecracker~\cite{firecracker}, a hypervisor for microVM sandboxes, by adding a new guest-memory backend and extending its snapshot APIs.
The guest-memory backend maps each VM's \ournamefs memory file with \texttt{MAP\_SHARED} and registers the corresponding memory regions with KVM.
The extended snapshot APIs interact with \ournamefs to create \ourname memory snapshots and restore VMs from them.
This integration approach could also be adapted to other hypervisors (e.g., QEMU~\cite{qemu}).

\paragraph{KVM extension.}
We extend KVM to interact with \ournamefs when establishing guest-to-host physical memory mappings.
For writes to shared pages, KVM forwards write faults to the filesystem, allowing \ournamefs to perform copy-on-write before KVM installs writable mappings and grants write access.

\paragraph{Coordinator.}
The coordinator provides E2B-compatible interfaces~\cite{agent-cloud-e2b} for sandbox creation, forking, and lifecycle management across nodes connected to the CXL memory pool.
For cross-node forking, it interacts with \ournamefs to coordinate snapshot sharing across nodes through \texttt{EXPORT} and \texttt{ACQUIRE} primitives, and uses RPC over shared memory (same as~\cite{cxl-rpc}) to send the file-record checksum to the target node and instruct it to acquire the exported snapshot.

\paragraph{Workflow.}
Figure~\ref{fig:implementation} shows the workflow for forking a sandbox from Node~A to Node~B. On Node~A, Firecracker uses \texttt{FICLONE} to create a memory snapshot of the sandbox (\mycirc{1}) and invokes \texttt{OWNER\_TRANSFER} to transfer the ownership of private pages to the snapshot and seal the snapshot (\mycirc{2}). The coordinator then invokes \texttt{EXPORT} to publish the snapshot to the CXL memory pool (\mycirc{3}); this operation writes back CPU cache lines for memory pages modified by Node~A. Afterward, the coordinator sends the exported file-record checksum to Node~B via RPC over shared memory (\mycirc{4}).
On Node~B, the coordinator imports the snapshot with \texttt{ACQUIRE} (\mycirc{5}), which verifies the file-record checksum and invalidates stale CPU cache lines associated with the snapshot's metadata and data. The coordinator then asks Firecracker to restore the VM. Firecracker uses \texttt{FICLONE} to create a new guest-memory backend file and uses this file to restore the sandbox (\mycirc{6}).

\begin{table}[t]
\centering
\footnotesize
\setlength{\tabcolsep}{2pt}
\renewcommand{\arraystretch}{1.08}
\begin{tabular}{@{}c|l@{}}
\toprule
\makebox[0.12\columnwidth]{\textbf{Types}} &
\begin{tabular}{@{}>{\raggedright\arraybackslash}m{0.46\columnwidth}>{\raggedright\arraybackslash}m{0.38\columnwidth}@{}}
\textbf{Interfaces} & \textbf{Descriptions}
\end{tabular} \\
\hline
\begin{tabular}{@{}c@{}}\textbf{Config.}\end{tabular} &
\begin{tabular}{@{}>{\raggedright\arraybackslash}m{0.46\columnwidth}>{\raggedright\arraybackslash}m{0.38\columnwidth}@{}}
mkfs -{}-host-count \textit{N} & Make filesystem with \textit{N} host partitions (1,\allowbreak{} 2,\allowbreak{} 4,\allowbreak{} or 8). \\
\hline
mount -o host\_\allowbreak id=\textit{N} & Mount filesystem and select the host's partition by ID \textit{N}.
\end{tabular} \\
\hline
\begin{tabular}{@{}c@{}}\textbf{File}\\\textbf{control}\end{tabular} &
\begin{tabular}{@{}>{\raggedright\arraybackslash}m{0.46\columnwidth}>{\raggedright\arraybackslash}m{0.38\columnwidth}@{}}
ioctl(\textit{dst\_\allowbreak fd},\allowbreak{} FICLONE,\allowbreak{} \textit{src\_\allowbreak fd}) & Clone a file from \textit{src\_\allowbreak fd} to \textit{dst\_\allowbreak fd} via page sharing. \\
\hline
ioctl(\textit{dst\_\allowbreak fd},\allowbreak{} OWNER\_TRANSFER,\allowbreak{} \textit{src\_\allowbreak fd}) & Transfer page ownership from \textit{src\_\allowbreak fd} to \textit{dst\_\allowbreak fd}. \\
\hline
ioctl(\textit{fd},\allowbreak{} EXPORT,\allowbreak{} \&\textit{export\_\allowbreak req}) & Export a snapshot file \textit{fd} and return its checksum. \\
\hline
ioctl(\textit{fd},\allowbreak{} ACQUIRE,\allowbreak{} \&\textit{acquire\_\allowbreak req}) & Acquire an exported snapshot file \textit{fd}.
\end{tabular} \\
\bottomrule
\end{tabular}
\caption{\textbf{\ournamefs configuration and file control interfaces.}}
\label{tab:implementation:interfaces}
\end{table}

\begin{figure*}[t]
    \centering
    \includegraphics[height=0.11in]{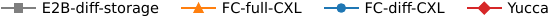}\par\vspace{1pt}
    \begin{minipage}{0.245\textwidth}
        \centering
        \includegraphics[width=\linewidth]{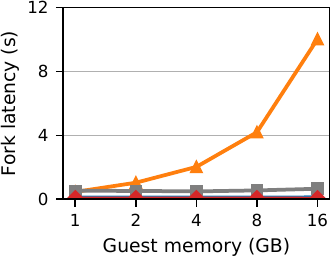}
        \caption*{(a) Fork on clean memory}
    \end{minipage}
    \hfill
    \begin{minipage}{0.245\textwidth}
        \centering
        \includegraphics[width=\linewidth]{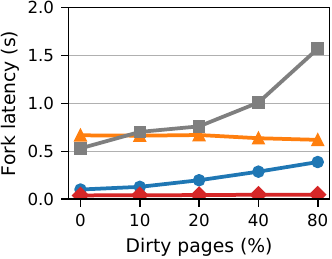}
        \caption*{(b) Fork with dirty pages}
    \end{minipage}
    \hfill
    \begin{minipage}{0.245\textwidth}
        \centering
        \includegraphics[width=\linewidth]{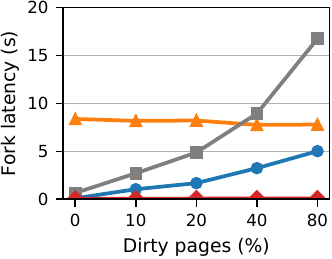}
        \caption*{(c) Fork with dirty pages}
    \end{minipage}
    \hfill
    \begin{minipage}{0.245\textwidth}
        \centering
        \includegraphics[width=\linewidth]{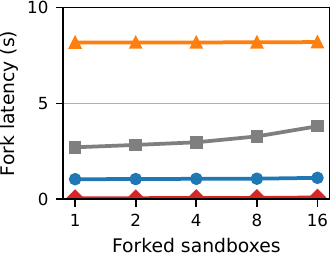}
        \caption*{(d) Fork under concurrency}
    \end{minipage}
    \caption{\textbf{Remote sandbox fork latency across guest memory sizes (a), dirty-page percentages (b--c), and numbers of forked sandboxes (d).} (b) and (c) use 1\,GB and 16\,GB sandboxes, respectively; (d) uses a 16\,GB sandbox with 10\% dirty pages. \ourname achieves consistently fast remote forking across varying
    guest memory sizes, the amount of dirty pages, and the number of forked sandboxes.}
    \label{fig:eval-remote-fork}
\end{figure*}

\begin{figure*}[t]
    \centering
    \includegraphics[height=0.11in]{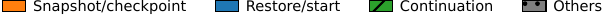}\par\vspace{-7pt}
    \begin{minipage}[t]{0.245\textwidth}
        \vspace{0pt}
        \centering
        \includegraphics[height=1.22in]{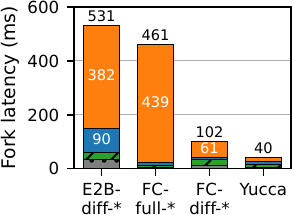}
        \caption*{(a) Fork on clean memory}
    \end{minipage}    \hfill
    \begin{minipage}[t]{0.245\textwidth}
        \vspace{0pt}
        \centering
        \includegraphics[height=1.22in]{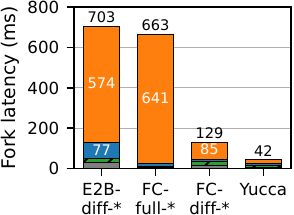}
        \caption*{(b) Fork with dirty pages}
    \end{minipage}    \hfill
    \begin{minipage}[t]{0.245\textwidth}
        \vspace{0pt}
        \centering
        \includegraphics[height=1.22in]{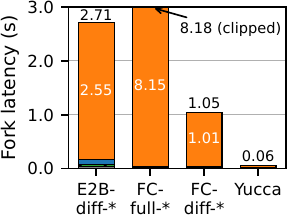}
        \caption*{(c) Fork with dirty pages}
    \end{minipage}    \hfill
    \begin{minipage}[t]{0.245\textwidth}
        \vspace{0pt}
        \centering
        \includegraphics[height=1.22in]{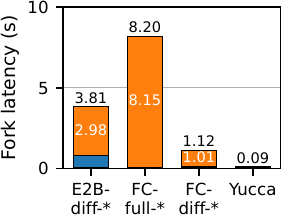}
        \caption*{(d) Fork under concurrency}
    \end{minipage}
    \caption{\textbf{Breakdown of remote fork latency.} (b) and (c) use 1\,GB and 16\,GB sandboxes, respectively, with 10\% dirty pages; (d) forks 16 sandboxes from a 16\,GB sandbox with 10\% dirty pages. Snapshot/checkpoint overhead dominates fork latency in the other approaches.}
    \label{fig:eval-fork-breakdown}
\end{figure*}

\section{Evaluation}
\label{sec:evaluation}
Our evaluation is conducted on a real CXL 2.0 memory pool and aims to answer the following questions:
\begin{itemize}[leftmargin=*]
		\item How efficiently can \ourname fork running sandboxes on remote nodes? (\S\ref{sec:evaluation:remote-fork})
		\item What performance benefits does \ourname provide for agent workloads? (\S\ref{sec:evaluation:agent-workloads})
		\item What are the overheads of each internal mechanism in \ourname? (\S\ref{sec:evaluation:extend})
\end{itemize}

\paragraph{Hardware.} We use two Intel Xeon servers connected through a CXL switch to an H3P CXL 2.0 memory pool~\cite{h3-cxl-memory-pool}. The memory pool contains four 256\,GB memory modules. Each server is equipped with a Xeon 6767P processor~\cite{intel-xeon-6767p}, 512\,GB DRAM, four PM1753 15.36\,TB SSDs~\cite{samsung-pm1753} and four NVIDIA RTX PRO 6000 GPUs (96\,GB memory)~\cite{nvidia-rtx-pro-6000-blackwell}. We expose the CXL memory modules to both servers as DAX devices.

\paragraph{Baselines.} We compare \ourname with the following baselines.
\begin{itemize}[leftmargin=*]
    \item \textit{\baselineetob}: The self-hosted E2B runtime~\cite{e2b-runtime}. It copies dirty pages relative to the ancestor snapshot into incremental snapshots and transfers them via NFS\footnote{For NFS, we also equip each node with an RDMA NIC and directly connect the two nodes via RDMA. Each node exports its SSD-backed snapshot directory to the other via NFS.} to fork sandboxes on another node. Forked sandboxes retrieve snapshot pages from storage upon page faults.
    \item \textit{\baselinefcfullcxl}: Firecracker's full snapshot~\cite{firecracker-snapshot-full} extended with CXL. We enable cross-node fork for Firecracker over CXL by applying the idea introduced by CXLFork~\cite{cxlfork} to microVMs. This approach copies the entire guest memory to the CXL memory pool, then resumes forked sandboxes on another node from this snapshot via copy-on-write.
    \item \textit{\baselinefcdiffcxl}: Firecracker's incremental snapshot~\cite{firecracker-snapshot-diff} extended with CXL.
    Unlike \baselinefcfullcxl, this approach copies only pages modified since the previous snapshot into the CXL memory pool for each fork, rather than the entire guest memory.
\end{itemize}

\paragraph{Pre-provisioning Firecracker processes.}
Following CXLFork's ghost-container pool~\cite{cxlfork}, we pre-provision a pool of \emph{empty} Firecracker processes on the target node.
Each process is initialized before a fork but has not loaded any state.
Upon a fork request, it is assigned to a sandbox and loads the snapshot.
We apply this configuration to all four approaches.

\subsection{Efficiency of Remote Sandbox Forking}
\label{sec:evaluation:remote-fork}
\ourname aims to achieve fast sandbox forking on remote nodes across variations in guest memory size, the amount of dirty pages, and the number of forked sandboxes. We quantify these benefits using microbenchmarks.

\paragraph{Methodology.} We use a simple program that randomly allocates and modifies guest memory to measure the efficiency of remote forking on clean memory and under different percentages of dirty pages. The program executes in a sandbox and pauses before producing its final output. We then fork the sandbox on a remote node, where the program resumes execution in the forked sandboxes. We measure the end-to-end fork latency, from when the fork operation is invoked until all forked sandboxes produce their outputs. 

\paragraph{Fork on clean memory.}
On clean memory (i.e., no extra data pages modified by the user program), \ourname maintains a nearly constant fork latency as guest memory increases from 1\,GB to 16\,GB (Figure~\ref{fig:eval-remote-fork}(a)).
\baselinefcdiffcxl and \baselineetob are also insensitive to memory size, but incur higher fork latencies than \ourname, as explained below.
In contrast, the fork latency of \baselinefcfullcxl grows from 0.46\,s to 10.03\,s because it copies the entire guest memory.

To examine these overheads more closely, we zoom in on the 1\,GB case in Figure~\ref{fig:eval-fork-breakdown}(a).
Even under clean memory, the sandbox contains pages modified by program initialization and guest OS activity.
Thus, both \baselineetob and \baselinefcdiffcxl must capture these changes, incurring snapshot/checkpoint costs of 382\,ms and 61\,ms, respectively.
Furthermore, they use userspace on-demand paging to determine whether each requested page comes from the base or diff snapshot and fetch it accordingly, which adds additional overhead during sandbox restoration and program continuation.
In contrast, \ourname avoids data copying and userspace on-demand paging via reference-based cloning and direct memory mapping, achieving a remote fork latency of 40\,ms.

\paragraph{Fork with dirty pages.} We select small and large sandboxes with 1\,GB and 16\,GB guest memory, respectively, and vary the percentage of dirty pages (i.e., data pages modified by the user program) before repeating the remote fork operation. As shown in Figures~\ref{fig:eval-remote-fork}(b) and~\ref{fig:eval-remote-fork}(c), \ourname maintains low fork latency with only a slight increase over clean memory. In contrast, \baselineetob and \baselinefcdiffcxl exhibit much larger increases in fork latency as the percentage of dirty pages grows, with snapshot/checkpoint overhead becoming the dominant bottleneck (see detailed breakdowns at 10\% dirty pages in Figures~\ref{fig:eval-fork-breakdown}(b) and~\ref{fig:eval-fork-breakdown}(c)).

For \baselinefcfullcxl, full-memory copying for snapshotting remains the dominant overhead.
Interestingly, its fork latency decreases as the percentage of dirty pages increases. This is because modifying these pages populates their page-table entries, which reduces minor page faults~\cite{redhat-demand-paging} during subsequent snapshot generation.
For example, in the 16\,GB sandbox, when dirty pages are increased from 0\% to 80\%, the minor page faults are reduced by 80.7\% during snapshot generation.

\ourname achieves fast forking across different percentages of dirty pages by avoiding data copying via reference-based cloning. Forking with dirty pages differs from forking on clean memory in two main aspects. First, when the program modifies more guest memory, \ourname uses copy-on-write and splits range-based radix-tree nodes to support fine-grained modifications. Although this increases the index size, copying the indexes incurs negligible overhead compared to copying entire dirty pages. Second, \ourname must flush dirty cache lines associated with the modified pages to ensure cross-node data consistency in the CXL 2.0 memory pool. As the number of dirty pages grows, the increase in fork latency is mainly due to this additional cache flushing.

\paragraph{Fork under concurrency.} We use a large sandbox (16\,GB guest memory) with 10\% dirty pages to evaluate the latency of concurrently forking multiple sandboxes. As shown in Figure~\ref{fig:eval-remote-fork}(d), \ourname maintains low fork latency, with only a slight increase as the number of concurrent forks increases. In contrast, the major overheads of \baselinefcdiffcxl and \baselinefcfullcxl come from memory copying for snapshotting, while the major overheads of \baselineetob come from both memory copying and storage access.

\ourname achieves fast forking of multiple sandboxes by optimizing concurrent restoration via per-CPU page reservations. When multiple sandboxes are restored concurrently on the same node, their copy-on-write operations contend for the filesystem's page allocators. \ourname reduces this contention by reserving pages in batches from the shared pool for each CPU. This optimization keeps restoration latency mostly stable as the number of concurrently restored sandboxes increases.
Forking 16 sandboxes adds approximately 30\,ms to \ourname's fork latency compared with a single sandbox fork (see breakdown in Figure~\ref{fig:eval-fork-breakdown}(d)), due to other host-side contention (e.g., KVM) during restoration since all microVMs concurrently resume their vCPUs and rebuild their EPT mappings.

\begin{tcolorbox}[findingbox]
	\textbf{Takeaway 1:} \ourname achieves consistently fast remote forking (40--90\,ms) of sandboxes across varying guest memory sizes, the amount of dirty pages, and the number of forked sandboxes, while other approaches suffer from significant memory-copying and storage-access overheads.
\end{tcolorbox}

\begin{figure*}[t]
    \centering
    \includegraphics[height=0.11in]{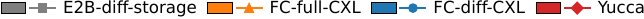}\par\vspace{1pt}
    \begin{minipage}{0.325\textwidth}
        \centering
        \includegraphics[width=\linewidth]{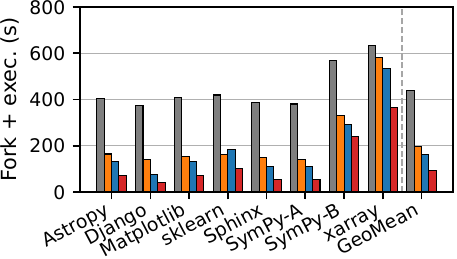}
        \caption*{(a) Fork and branch execution}
    \end{minipage}
    \hfill
    \begin{minipage}{0.325\textwidth}
        \centering
        \makebox[\linewidth][c]{\includegraphics[width=1.014\linewidth]{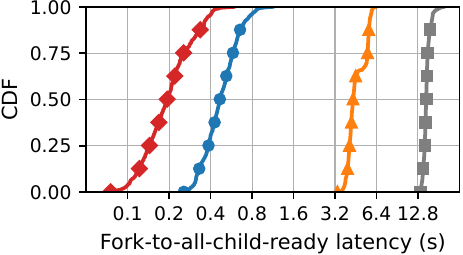}}
        \caption*{(b) Per-event fork latency}
    \end{minipage}
    \hfill
    \begin{minipage}{0.325\textwidth}
        \centering
        \includegraphics[width=\linewidth]{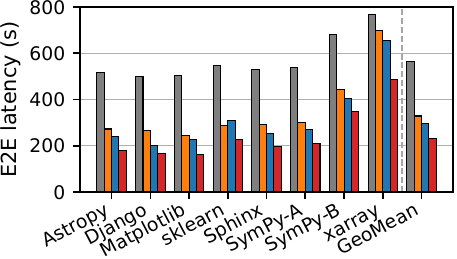}
        \caption*{(c) End-to-end agent workflow}
    \end{minipage}
    \caption{\textbf{Performance on agent workloads at three levels.} (a) compares agent execution latency including sandbox forking and branch execution; (b) shows the distribution of per-event fork latency; and (c) compares end-to-end latency, including model inference on GPU in addition to agent execution. The rightmost GeoMean group in (a) and (c) is the geometric mean of absolute latency across the eight workloads.}
    \label{fig:eval-agent-workloads}
\end{figure*}

\subsection{Performance on Agent Workloads}
\label{sec:evaluation:agent-workloads}
With \ourname, AI agents can scale compute resources beyond a single node and reuse intermediate states via cross-node sandbox forking, which can substantially reduce agent task latency when workloads exceed a single node's capacity. We evaluate this benefit using real agent workloads.

\paragraph{Methodology.} We use eight software engineering tasks from SWE-bench~\cite{jimenez2024swebench}. These tasks resolve real-world issues from seven repositories: Astropy, Django, Matplotlib, scikit-learn, Sphinx, SymPy, and xarray. We use Qwen3.8-27B served by vLLM to drive the agents. For each task, the agent performs 25 best-of-four generations. At every generation, four independent sandboxes (4\,GB memory) execute the actions and target tests, and a selector chooses the best state continued by the next generation. Thus, each agent task contains 25 fork points and a total of 100 branch executions. We record the model-generated action tree once, replay the same immutable trace for every mechanism, and include the same measured model path once in each end-to-end result. For each fork operation, we keep the parent sandbox on the same node, and fork child sandboxes onto another remote node.

\paragraph{Agent execution latency.}
Figure~\ref{fig:eval-agent-workloads}(a) compares agent execution latency, including sandbox forking and branch execution. Across eight workloads, \ourname achieves geometric-mean speedups of 4.69$\times$, 2.11$\times$, and 1.74$\times$ over \baselineetob, \baselinefcfullcxl, and \baselinefcdiffcxl, respectively. These gains mainly arise from faster cross-node sandbox forking. To dive into this benefit, Figure~\ref{fig:eval-agent-workloads}(b) further shows the distribution of per-event fork latency. Across all fork events per candidate, \ourname reduces the median fork latency by 76.05$\times$, 22.35$\times$, and 2.42$\times$ over \baselineetob, \baselinefcfullcxl, and \baselinefcdiffcxl, respectively. Accumulated over 25 fork points per workload, these event-level savings explain the substantial reductions in overall agent execution latency.

\paragraph{Agent execution latency with inference.}
Figure~\ref{fig:eval-agent-workloads}(c) compares end-to-end latency, which includes model inference on GPU in addition to agent execution. Across the eight workloads, \ourname achieves geometric-mean end-to-end speedups of 2.46$\times$, 1.43$\times$, and 1.29$\times$ over \baselineetob, \baselinefcfullcxl, and \baselinefcdiffcxl, respectively. These speedups are lower than the corresponding execution-latency speedups because model inference accounts for a common portion of end-to-end latency across all candidates, diluting the relative benefit of faster cross-node forking. Nevertheless, since each workload performs repeated fork operations along its critical path, \ourname's lower fork latency still translates into substantial end-to-end improvements.
With faster or more highly parallel model inference, sandbox forking will account for a larger fraction of end-to-end latency. Therefore, \ourname's end-to-end benefits are expected to become more pronounced as model serving improves.

\begin{tcolorbox}[findingbox]
	\textbf{Takeaway 2:} Across eight real agent workloads, \ourname achieves the lowest execution latency, with geometric-mean speedups of 4.69$\times$, 2.11$\times$, and 1.74$\times$ over \baselineetob, \baselinefcfullcxl, and \baselinefcdiffcxl, respectively.
\end{tcolorbox}

\begin{figure}[t]
    \centering
    \includegraphics[width=0.75\linewidth]{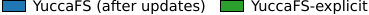}\par\vspace{2pt}
    \begin{minipage}{0.49\linewidth}
        \centering
        \includegraphics[width=\linewidth]{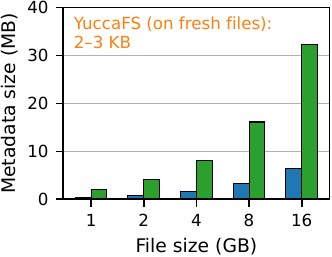}
        \caption*{(a) Metadata space}
    \end{minipage}\hfill
    \begin{minipage}{0.49\linewidth}
        \centering
        \includegraphics[width=\linewidth]{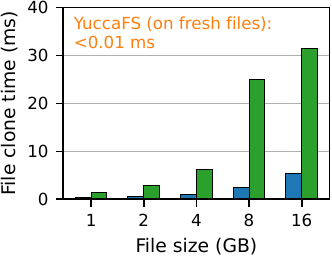}
        \caption*{(b) File clone time}
    \end{minipage}
    \caption{\textbf{Metadata space consumption and file clone latency.} Range-based metadata is measured on fresh files and after the key-value workload with 70\% reads and 30\% updates; the explicit layout, where each leaf entry maps a single 4\,KB page, provides the baseline.}
    \label{fig:eval-metadata-clone}
\end{figure}

\subsection{Ablation Studies for Internal Mechanisms}
\label{sec:evaluation:extend}
To understand the contribution and overheads of each internal mechanism, we now evaluate individual mechanisms through a series of ablation studies.

\paragraph{Metadata space efficiency.} \ournamefs uses a range-based radix tree to reduce the amount of metadata, which enables fast cloning for large guest memory files. We evaluate its space efficiency by comparing two metadata layouts: a range-based radix tree used by \ournamefs by default and an explicit radix tree in which each leaf entry points to a single 4\,KB file page (\ournamefs-explicit). For fresh files ranging from 1\,GB to 16\,GB with contiguous memory blocks, \ournamefs requires only 2--3\,KB of metadata, whereas \ournamefs-explicit requires 2.02--32.25\,MB (Figure~\ref{fig:eval-metadata-clone}(a)).

We further run a representative key-value workload with 70\% reads and 30\% updates on fresh files to measure metadata space consumption after updates. The workload uses a 90\,/\,20 hotspot distribution over an active region covering 20\% of the file. Updates trigger copy-on-write at 4\,KB page granularity, which splits range-based radix-tree nodes and increases the index size. \ournamefs requires 412\,KB--6.41\,MB of metadata after this workload (see blue bars in Figure~\ref{fig:eval-metadata-clone}(a)), approximately 20\% of the space required by \ournamefs-explicit.

\paragraph{File clone efficiency.} We compare the file clone efficiency of \ournamefs and \ournamefs-explicit under the two scenarios described above. On fresh files ranging from 1\,GB to 16\,GB, \ournamefs takes less than 0.01\,ms to clone a file, whereas \ournamefs-explicit takes 1.48--31.48\,ms (Figure~\ref{fig:eval-metadata-clone}(b)). The clone time of \ournamefs-explicit generally increases with file size, while \ournamefs remains nearly constant, achieving a speedup of approximately 5,940$\times$ for the 16\,GB file. After the workload with 70\% reads and 30\% updates, \ournamefs still takes less than 5.4\,ms across these file sizes, achieving a speedup of 5.89$\times$ over \ournamefs-explicit for the 16\,GB file.

\begin{tcolorbox}[findingbox]
\textbf{Takeaway 3:} \ournamefs reduces metadata space from 2--32\,MB to 2--3\,KB for files with contiguous data. Even on fragmented files, it uses about 80\% less space than page-granular indexing. This enables fast reference-based cloning with up to a 5,940$\times$ speedup over page-granular indexing.
\end{tcolorbox}

\paragraph{Overhead of software-based consistency.} \ourname utilizes software-based consistency to operate on commercially available CXL 2.0 memory pools. We evaluate its overhead by comparing \ourname with this software-based consistency mechanism enabled and disabled. When disabling this consistency mechanism, \ourname needs to rely on future CXL 3.0 hardware support. Therefore, we run \ourname on a single node and fork sandboxes across sockets to emulate hardware-supported consistency. 
We use the same four cases as Figure~\ref{fig:eval-fork-breakdown}(a)--(d) to evaluate the overhead of this mechanism on clean memory, dirty memory, and concurrent forks.

\begin{figure}[t]
    \centering
    \includegraphics[width=0.98\linewidth]{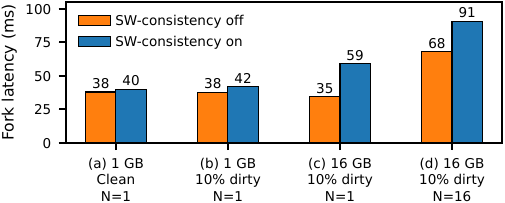}
    \caption{\textbf{Overhead of software-based consistency.} (a) uses a clean 1\,GB sandbox; (b) and (c) use 1\,GB and 16\,GB sandboxes with 10\% dirty pages; (d) uses a 16\,GB sandbox with 10\% dirty pages and 16 concurrent forks. N denotes the number of forked sandboxes.}
    \label{fig:eval-software-consistency}
\end{figure}

For the clean 1\,GB sandbox, enabling software-based consistency adds only 2\,ms to the fork latency (Figure~\ref{fig:eval-software-consistency}(a)) due to flushing CPU cache lines for \ournamefs metadata. With 10\% dirty pages, the overhead of software-consistency is 4\,ms for the 1\,GB sandbox (Figure~\ref{fig:eval-software-consistency}(b)) and 24\,ms for the 16\,GB sandbox (Figure~\ref{fig:eval-software-consistency}(c)), respectively. The increased latency on these cases with dirty pages mainly comes from flushing CPU cache lines for modified pages. \ourname optimizes this overhead by traversing the radix index to identify modified pages and parallelizing cache-line writeback across CPU cores. With 16 concurrent forks (Figure~\ref{fig:eval-software-consistency}(d)), enabling software consistency increases fork latency by 23\,ms. The overhead of software-based consistency under concurrent forks is similar to that under single fork, because the CPU cache flushing is only required once on the source and target nodes regardless of the number of forked sandboxes.

\begin{tcolorbox}[findingbox]
	\textbf{Takeaway 4:} \ourname's software-based consistency adds only 2--24\,ms to fork latency across the clean, dirty, and concurrent cases. This enables cross-node sandbox forking with low consistency overhead on CXL 2.0 hardware.
\end{tcolorbox}

\begin{figure}[t]
    \centering
    \includegraphics[width=0.82\linewidth]{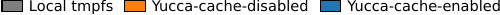}\par\vspace{2pt}
    \begin{minipage}{0.49\linewidth}
        \centering
        \includegraphics[width=\linewidth]{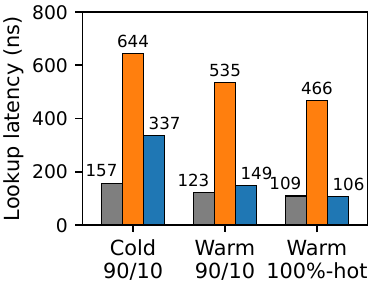}
        \caption*{(a) Read effectiveness}
    \end{minipage}\hfill
    \begin{minipage}{0.49\linewidth}
        \centering
        \includegraphics[width=\linewidth]{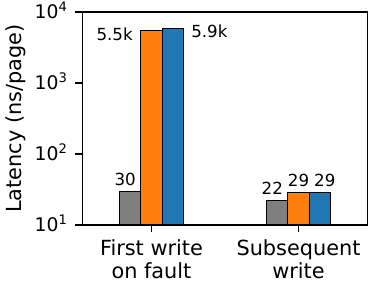}
        \caption*{(b) Write overhead}
    \end{minipage}
    \caption{\textbf{Effectiveness and overhead of caching.} (a) Lookup latency for a 4\,GB mapping. Cold and warm denote cache state; 90/10 sends 90\% of lookups to the hot region and 10\% across the full mapping, whereas 100\%-hot sends all lookups to the hot region. (b) First and subsequent write latency after caching 10\% of mapping.}
    \label{fig:eval-cache-ablation}
\end{figure}

\paragraph{Effectiveness and overhead of caching.}
\ournamefs uses local DRAM on each node to cache frequently accessed pages for better performance. To evaluate this mechanism, we compare \ournamefs with its cache enabled (the default), \ournamefs with its cache disabled (using only CXL memory), and a local tmpfs baseline (using only local DRAM). To evaluate read effectiveness, we use a 4\,GB key-value mapping with a 256\,MB hot region. Of all lookups, 90\% target the hot region, while the remaining 10\% span the entire mapping. Before warm-up (i.e., cold 90/10 in Figure~\ref{fig:eval-cache-ablation}(a)), caching provides a 1.91$\times$ speedup, although it remains 2.14$\times$ slower than local tmpfs because this phase includes page promotion. After warm-up (i.e., warm 90/10), caching provides a 3.59$\times$ speedup and is only 1.21$\times$ slower than local tmpfs. When all lookups target the hot region (i.e., warm 100\%-hot), caching provides a 4.40$\times$ speedup and matches local tmpfs latency.

To evaluate the write overhead of caching, we first read 10\% of a 1\,GB mapping to populate the cache and then write each selected page once. Each write fault invalidates the corresponding cached page before triggering copy-on-write in CXL memory. This invalidation increases write latency from 5.5 to 5.9\,$\mu$s per page, adding around 407\,ns, or 7.4\% (Figure~\ref{fig:eval-cache-ablation}(b)). Once the cached pages have been invalidated, subsequent writes incur no further cache-related overhead.

\begin{tcolorbox}[findingbox]
	\textbf{Takeaway 5:} \ournamefs's local-DRAM cache accelerates hot/cold mixed reads by 1.91--4.40$\times$ and reaches local-DRAM latency for a reused hot region, while cache invalidation adds only 7.4\% to writes to cached pages.
\end{tcolorbox}

\section{Related Work}
\label{sec:related}
\paragraph{Agent sandbox optimizations.} Various optimizations have been proposed for agent sandboxes.
DeltaBox~\cite{agent-sandbox-1}, Crab~\cite{agent-sandbox-3}, StateFork~\cite{statefork}, and TClone~\cite{tclone} reduce checkpoint, rollback, or fork costs via incremental state capture, semantics-aware checkpointing, and branchable execution.
AgentCgroup~\cite{agentcgroup} and TenonAgent~\cite{tenonagent} manage sandbox resources and memory residency for agent workloads.
CUA-Sandbox~\cite{cua-sandbox} improves computer-use environments, and SpecBox~\cite{specbox} schedules sandbox work.
These works address different problems for agent sandboxes, whereas \ourname focuses on remote forking.

\paragraph{Remote fork.}
SnowFlock~\cite{snowflock} proposes cross-host VM forking for stateful jobs.
REAP~\cite{ustiugov2021reap} and SnapFaaS~\cite{snapfaas} accelerate serverless VM restoration, and AFaaS~\cite{afaas} reduces cold-start costs with shared seeds.
Mitosis~\cite{rdma-fork} optimizes remote forking using RDMA, CXLFork~\cite{cxlfork} leverages CXL shared memory, and TrEnv~\cite{trenv} and Aquifer~\cite{cxl-rdma-fork} combine RDMA and CXL.
\ourname targets agent sandboxes that repeatedly capture intermediate states and fork across nodes on the critical path.

\paragraph{Systems on CXL shared memory.}
Recent work increasingly uses CXL shared memory to redesign systems.
HydraRPC~\cite{hydrarpc} and RPCool~\cite{rpcool} redesign RPC, Oasis~\cite{oasis} pools PCIe devices, and Beluga~\cite{cxl-rpc} shares KV caches.
Duhu~\cite{duhu} provides a shared object store for distributed processing, Borges~\cite{borges} builds a distributed shared log, and CtXnL~\cite{ctxnl}, Tigon~\cite{tigon}, and Pasha~\cite{pasha} accelerate transactions.
At lower layers, CXL-SHM~\cite{cxl-dsm-failure} manages shared memory under partial failures, Cxlalloc~\cite{cxlalloc} provides shared-memory allocation, DaxFS~\cite{cxl-daxfs} provides a lock-free shared filesystem, and DPC~\cite{dpc} builds a distributed page cache.
Inspired by these systems, \ourname uses CXL shared memory for remote fan-out.

\section{Conclusion}
\label{sec:conclusion}
\ourname is a memory management system for microVM sandboxes in agent clouds.
It utilizes a distributed in-memory filesystem as the abstraction for sandbox memory management and introduces three mechanisms to enable direct sandbox fan-out across nodes connected to a CXL memory pool.
Our experiments demonstrate its efficiency across microbenchmarks and agent workloads on CXL~2.0 hardware.

\bibliographystyle{updateplainurl}
\bibliography{bibliography}

\end{document}